\documentclass[aps,pre,reprint,sortedaddress,amsmath,amssymb]{revtex4-2}

\usepackage{graphicx}
\usepackage{dcolumn}
\usepackage{bm}
\usepackage{mathrsfs}
\usepackage{breqn}
\usepackage{psfrag}
\usepackage{color}
\usepackage{appendix}
\usepackage{enumitem}
\usepackage{float}
\usepackage{enumerate}
\newcommand{\cu}
{\affiliation{Department of Physics, University of Calcutta,
92 Acharya Prafulla Chandra Road, Kolkata 700009, India.}}
\newcommand{\jnu}
{\affiliation{School of Computational and Integrative Sciences, 
Jawaharlal Nehru University, New Delhi-110067, India}}

\begin{document}

\preprint{APS/123-QED}

\title{Persistence in zero temperature dynamics in the Hopfield model}

\author{Sk Samiul Hq}
\email{sksami53$\_$sit@jnu.ac.in}

\author{Anirban Chakraborti}
\email{anirban@jnu.ac.in}

\jnu

\author{Parongama Sen}
\email{parongama@gmail.com}
\cu
\date{\today}

\begin{abstract}
Persistence probability $P(t)$ that a spin has not flipped by time $t$, is a well studied topic in Ising and Potts ferromagnets, where power law decay of $P(t)$ has been observed. In disordered systems, frustration tends to freeze the dynamics at low temperatures and the few available studies on persistence show an exponential decay of $P(t)$  before it  saturates to a non-zero value.  We study the Hopfield model of neural network represented by  Ising spins on a fully connected graph with Hebbian couplings, using zero-temperature Glauber dynamics. Starting from two different initial configurations, the persistence probability here shows a power law decay in certain cases and is seen to obey a finite size scaling form.
We also study the dynamics of spin flips. Different exponents are estimated and the results indicate that the timescales of the persistence and the coarsening phenomena are different.
\end{abstract}

\maketitle

\section{Introduction}

Persistence in  spin models \cite{Bray2013Persistence} 
%Manoj_PhysRevE_2000,feather1962study} 
is an extensively studied topic. In the Ising model, the persistence probability $P(t)$ is defined as the fraction of  spins which  have not changed their initial  sign till the observation time $t$. On regular lattices, following a zero temperature quench,  $P(t)$ typically shows a power law behavior $P(t) \sim t^{-\theta}$, where $\theta$ is an independent exponent not related to any static or dynamical exponent. In one dimension, the value of $\theta$ is exactly known \cite{Derrida1996exact,Derrida1996}, while in higher dimensions, only
numerical estimates are available \cite{stauffer,Blanchard2014Persistence}. 
Similar to the Ising model, studies in the $q$ state Potts model have also been made \cite{B.Derrida_1994,Potts2,DERRIDA1996604}.

On lattices of finite size $L$, the persistence probability saturates at a value dependent on $L$ only and is known to follow the scaling behavior \cite{Manoj_PhysRevE_2000}
\begin{equation}
    P(t,L) = L^{-\gamma} f(t/L^z)
\label{scaling-eq1}
\end{equation}
where the scaling function $f(x)$ is a constant for large $x$  and  behaves as $x^{-\theta}$ for small values of $x$.   As $P(t) \sim t^{-\theta} $, for small $t$, one gets $\gamma= z\theta$. It has been also argued that 
 $z\theta  = d - d_f$ where $d_f$ is the fractal
dimension of the fractal structure formed by the persistent sites at late time \cite{RAY200297,Manoj_2000}. However, there is some debate about whether $z$ is simply the dynamic exponent 
associated with the growth of the domains or a different exponent \cite{Soham_preprint}.

Persistence probability in disordered systems is comparatively less studied  \cite{Newman_1999,Jain_disordered}. Due to the frustration, the system here often gets frozen in nonequilibrium steady states such that the persistence probability saturates. In the few cases studied,  $P(t) - P(\infty)$ shows an exponential decay.  

We investigate persistence probability in the Hopfield model which was primarily constructed for associative memory at zero \cite{Hopfield}.  It involves neurons represented by  Ising spins on a fully connected network while the interactions are calculated according to the Hebb rule. Both negative and positive interactions exist between the spins here leading to frustration. We check for finite size scaling of the above form and the manner of decay of the persistence probability using different initial conditions. % different  networks

Dynamics in the Hopfield model have been studied earlier by estimating the retrieval time both in absence and presence of noise \cite{mahua_jstat,GHOSH199223}. Some theoretical results under special conditions were derived in \cite{KOMLOS1988239} showed that the  convergence could take place very fast, varying with the system size $N$  as $\mathcal{O} (\log\log N)$. Spin-spin correlation in time was studied at nonzero temperatures in \cite{Marcelo_out_of_eq,Gusman_2005} using parallel dynamics. 
We study here the dynamics  of the fractions of spins which flip at every time step to extract a timescale from it. Using the exponent values extracted from the finite size scaling analysis, our objective is to check whether the timescales associated with the  persistence and spin flips are comparable.  

In sec II, we give the details of the model and quantities calculated. Results are presented in section III following a short summary in the last section.

\section{Model and quantities calculated}

The Hopfield model Hamiltonian  for a system of $N$ spins (neurons) is given by

\begin{equation}
H = -\frac{1}{2}\sum_{i\neq j}^N J_{ij}s_i s_j
\label{Hamilt}
\end{equation}
where $J_{ij}$ are calculated using the Hebb rule:
\begin{equation}
J_{ij} = \frac{1}{N}\sum_{\mu=1}^{P}
\xi_i^\mu \xi_j^\mu,\qquad i\neq j,
\label{Hebb}
\end{equation}
where $P$ is the total number of learned patterns and $\alpha = P/N$ determines the efficiency of the network; here $J_{ii}=0$ . The Hopfield model was proposed to mimic associative memory which means the retrieval of  a learned pattern from a partially  distorted input pattern. It was found that in absence of thermal noise, such retrieval is possible  provided $  \alpha < \alpha_c \approx 0.138$ \cite{PhysRevLett.55.1530}.
At small values of $\alpha$, the minima in the energy landscape are formed more or less close to the learned patterns; with $\alpha > \alpha_c$, 
the minima are shifted such that the system may get trapped in the  spurious minima. 

In order to study the persistence probability, we employ zero-temperature Glauber dynamics,  and the initial configuration is chosen in two ways:\\
(i) it is totally random \\
(ii) it is close to one of the learned patterns.\\ 
In case (i), it is expected that the system will get locked into one of the  spurious minima. 
On the other hand, for (ii), if the initial deviation is small and if the fraction of patterns is less than $\alpha_c$, the system quickly settles into the 
desired minimum value. 
In case (ii), one can also categorize the spins into two classes: the ones which have $s_i(t=0) = \xi_i$ (aligned) and those for which $s_i(t=0) = -\xi_i$ (non-aligned).  

%Along with the persistence probability we also calculate the time to reach the steady state which we call the freezing time {\color {red} point to be discussed}.

%Apart from calculating the persistence probability in fully connected networks, we also study the same on a small world Watts Strogatz type network. 

We also calculate the fraction of spins which flip as a function of time. Generally it is found have a  power law form for nearest-neighbour Ising spins on lattices.
Using finite size scaling, we attempt to extract the different exponents. 

In the simulations, we have used system sizes varying from $N = 1000$ to $N = 5000$ and for each set of parameters, generated up to 500 number of configurations
to make the disordered averaging.

\section{Results}
In this section we discuss the preliminary results obtained using both the starting conditions.
For quick reference, we have summarised the notations used in Table \ref{Table1}.
%\begin{center}
%\fbox{%
%  \begin{minipage}{0.85\columnwidth}
%  \small
%  \centering\textbf{Notation used in scaling}\par\smallskip
\begin{table}[h]
  \begin{tabular}{|c|l|}
\hline
$P_r, P_c$ & Persistence probability in random/cued cases\\
\hline
$F_r, F_c$ & Fraction of spins flipped in random/cued cases\\
\hline
 $\gamma^p_r$ &  System size  exponent (for $P_r$) \\
 \hline
$z^p_r$      & Time-scaling exponent (for $P_r$) \\
\hline
$\theta_p$   & Persistence exponent (from $P_r$) \\
\hline
$\gamma^p_c$ & Size scaling exponent (for $P_c$) \\
\hline
$z^p_c$      & Time-scaling exponent (for $P_c$) \\
\hline
$\gamma^f_r$ & System scaling exponent (for $F_r$) \\
\hline 
$z^f_r$      &  Time-scaling exponent (for $F_r$) \\
\hline
$\theta_f$   &  Flip exponent (from $F_r$) \\
\hline

  \end{tabular}
%   \caption{Notation used in scaling}
%  \end{table}
\caption{Notations used}
    \label{Table1}
\end{table} 
%   \end{minipage}%

%\end{center}
%{\color {red} Notation for flipping fraction $F$ or $f_{flip}$ ? }

\subsection{Initial state random}

\begin{figure*}[t]
    \centering
    %\textbf{Finite size scaling of Persistence}\par\medskip
    \includegraphics[width=0.8\linewidth]{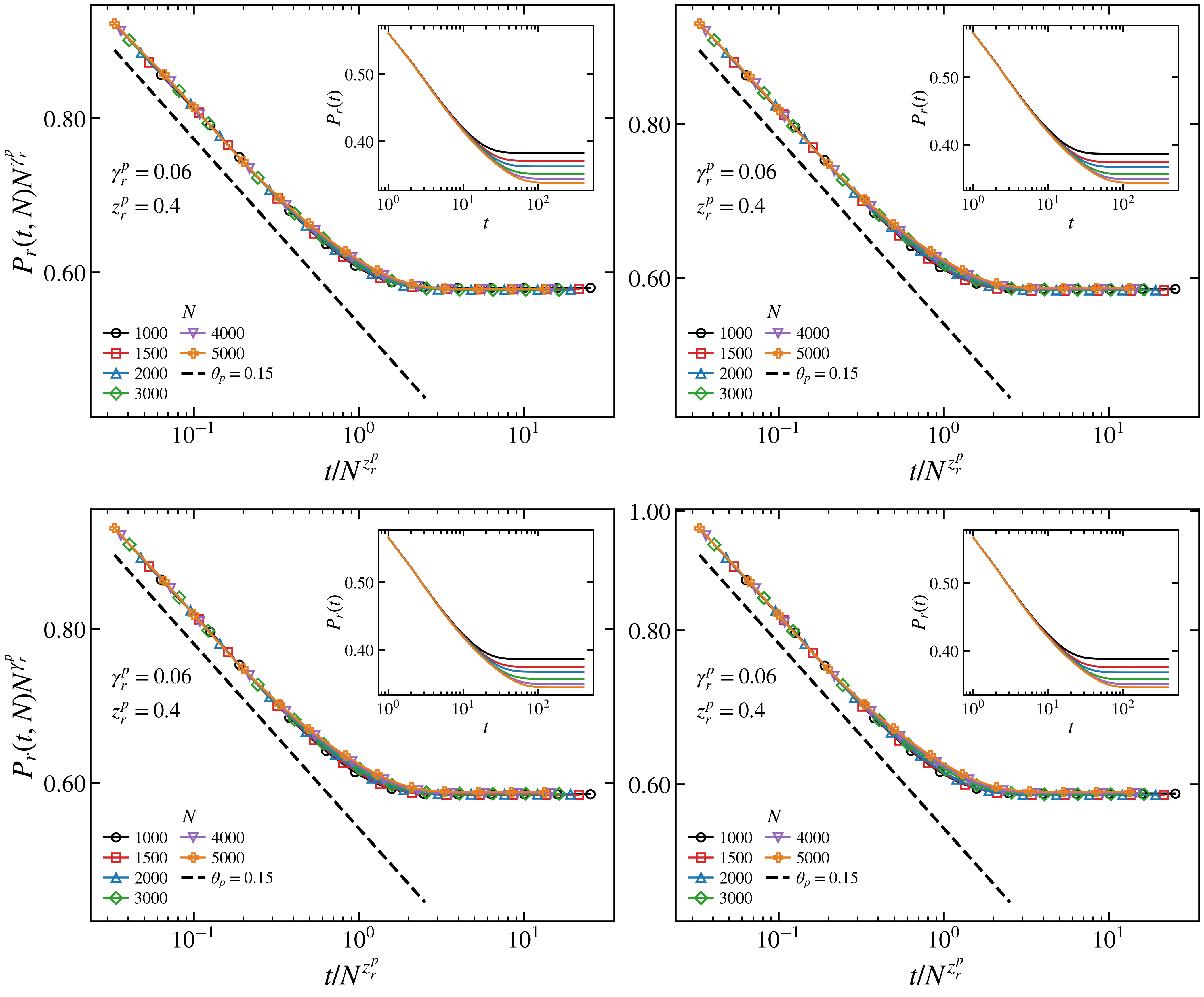}
    \caption{Finite-size scaling of the persistence probability $P_r(t,N)$ for $\alpha=0.1,0.135,0.14$, and $0.15$ with $N$=$1000$–$5000$. The rescaled data, $P_r(t,N)(N)^{\gamma^p_r}$ against $t/(N)^{z^p_r}$, exhibit a collapse with exponents $\gamma^p_r=0.06\pm0.012$ and $z^p_r=0.4$. The data for different N values were found to collapse to a single curve for $\theta_p = 0.15$. The dynamics exponent $z_{dyn}\sim 0.06 \pm0.003$. Insets show the decay of persistence probability $ P_r(t, N) $ and saturated at different $\ P_{r,sat}$ for different N.}
    \label{fig:random_collapse}
\end{figure*}

The persistence probabilities plotted against time for any $\alpha$ show an initial decay region, independent of $N$,  followed by a saturation. The saturation value $P_{sat}$ depends on the system size. The data are shown in the insets in FIG. \ref{fig:random_collapse}.

%We attempt a scaling form  where we use $N$, the system size and 
We note that a data collapse can be achieved  when $P(t)N^{\gamma^p_r} $ is plotted against the scaling 
argument $\frac{t}{N^z_r}$, i.e.,   

\begin{equation}
       P_r(t,N)=(N)^{\gamma^p_r}f\left(\frac{t}{N^{z_r^p}}\right).
%    \quad \text{or} \quad
%   P(t,N)=t^{-\theta}g\left(\frac{t}{(\ln N)^z}\right).
\label{persist-random}
      \end{equation}

Here the superscript $p$ corresponds to persistence and the subscript $r$ is for the random initial condition chosen. 

%% tau vs ln(N)

%\begin{itemize}
%    \item Persistence exhibits finite-size scaling consistent with
%\begin{widetext}
  
%\end{widetext}
The scaling function $f(x)$ behaves as $x^{-\theta_p}$ for small $x$ with  $z^p_r\theta_p  = \gamma^p_r$, and is a constant for large $x$. The collapse for different $N$ values takes place with 
$\gamma^p_r \approx 0.06$ and $z^p_r \approx 0.4$ giving $ \theta \approx 0.15$,  as shown in FIG. \ref{fig:random_collapse}.  All these values show no significant dependence on $\alpha$. 

From the above analysis, we conclude that the persistence behaves as $t^{-\theta_p}$ before saturating and $\theta_p \approx 0.15$ is the persistence exponent.

    We also estimate $N_{flip}(t)$,  the number of spins flipping at every step and find that it also reaches a saturation at large times. Writing the fraction $F_r(t,N)  = N_{flip}/N$ for the random initial configuration case,
    it is possible to collapse the data in the form 
    
%% N_flip Scaling

\begin{figure*}[b]
    \centering
    %\textbf{Finte scaling of $N_{flip}$}
    \includegraphics[width=0.8\linewidth]{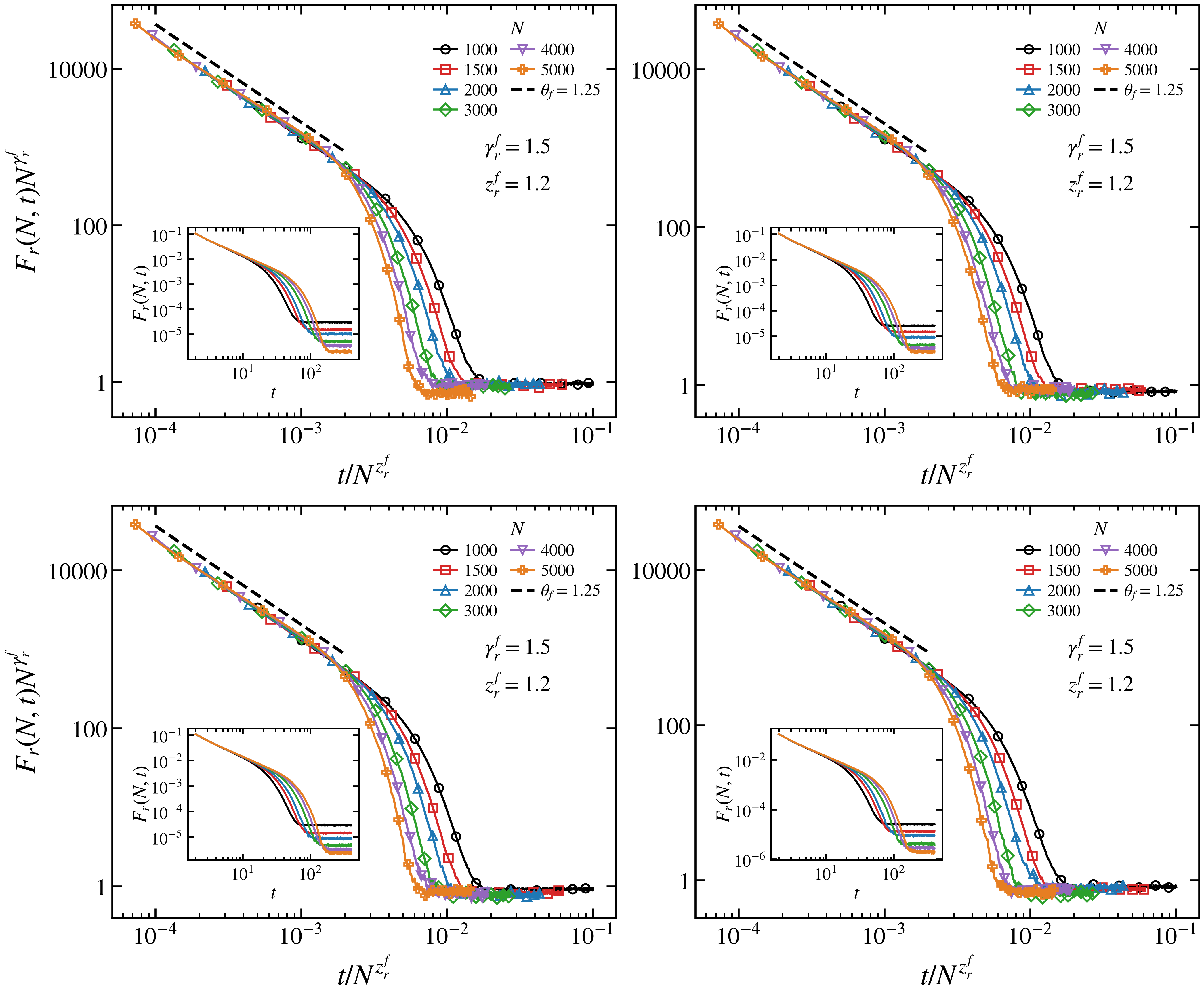}
    \caption{Finite-size scaling of the spin-flip activity \(F_{r}=N_{\mathrm{flip}}(t)/N\) for random initial configurations at \(\alpha=0.120,\ 0.135,\ 0.140,\) and \(0.150\). The scaled quantity \(F_{r}(t,N)N^{\gamma^f_r}\) is plotted against \(t/N^{z^f_r}\), with \(\gamma^f_r=1.5\) and \(z^f_r=1.2\). The black dashed lines represent the power-law behavior \(F_r(t,N)N^{\gamma^f_r}\sim(t/N^{z^f_r})^{-\theta_f}\), with \(\theta_f=1.25\). The curves exhibit an early-time scaling collapse, followed by size-dependent deviations and eventual saturation. The insets show the corresponding unscaled normalized flip activity.}
    \label{fig:random_N_flip}
\end{figure*}

\begin{equation}
     F _r(t,N)=N^{-{\gamma^f_r}} g\left(\frac{t}{N^{z_r^f}}\right)
%    \quad \text{or} \quad
%   P(t,N)=t^{-\theta}g\left(\frac{t}{(\ln N)^z}\right).
\label{flip-random}
      \end{equation}
      where $g$ is a scaling function. The superscript $f$ corresponds to flip. We use different notations for all the exponents, e.g., $z_r^p$ and $z^f_r$ as they  are found to have different values. 
FIG.~\ref{fig:random_N_flip} shows the decay of the fraction of flipping spins. With $\gamma^f_r=1.5$ and $z_r^f=1.2$ in Eq.~\eqref{flip-random}, the curves for different system sizes nearly collapse with $g(x)\sim x^{-1.25}$ for $x < 10^{-3}$. For $x > 0.02$,   the curves again merge where $g(x)$ is  independent of $x$, however, in an intermediate range pf $x$, where the decay becomes faster,  we do not get a collapse. The insets show the raw data for different sizes.
    
    \vspace{1em} % Vertical space between rows
    
\subsection{Initial pattern cued}

\begin{figure*}
    \centering
    \includegraphics[width=0.85\linewidth]{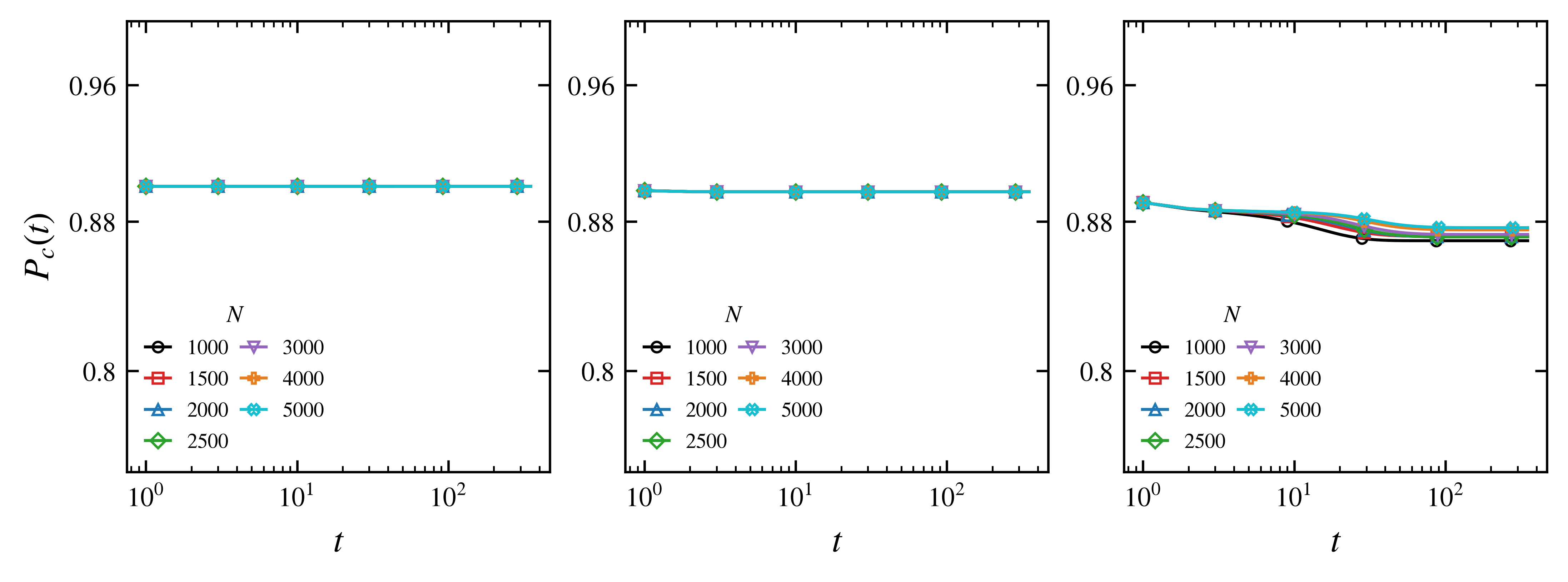}
    \caption{Persistence probability $P(t)$ plotted against time for cued pattern, shown, for small $\alpha < \alpha_c$ [0.05, 0.1, 0.134].}
    \label{fig:cue_persistane_below}
\end{figure*}

We next consider the case when the initial configuration is very close to a learned pattern, which we call a cued pattern. We allow an initial deviation of 10\% from the learned pattern.
In this case, the persistence probability shows no significant dependence 
on the system size $N$ unless $\alpha $ is close to $ \alpha_c$ as shown in FIG. \ref{fig:cue_persistane_below}. 
In fact, for small $\alpha$, the time dependence is also negligible. This is consistent with the results of earlier studies where it was found that the Hopfield model  reaches a steady state very fast for small $\alpha$ and zero temperature \cite{KOMLOS1988239}. The persistence probability stays close to 0.9. This signifies that only the spins not aligned to the patterns undergo a flip right at the beginning while the aligned spins do not flip at all. 

\begin{figure*}
    \centering
    \includegraphics[width=0.85\linewidth]{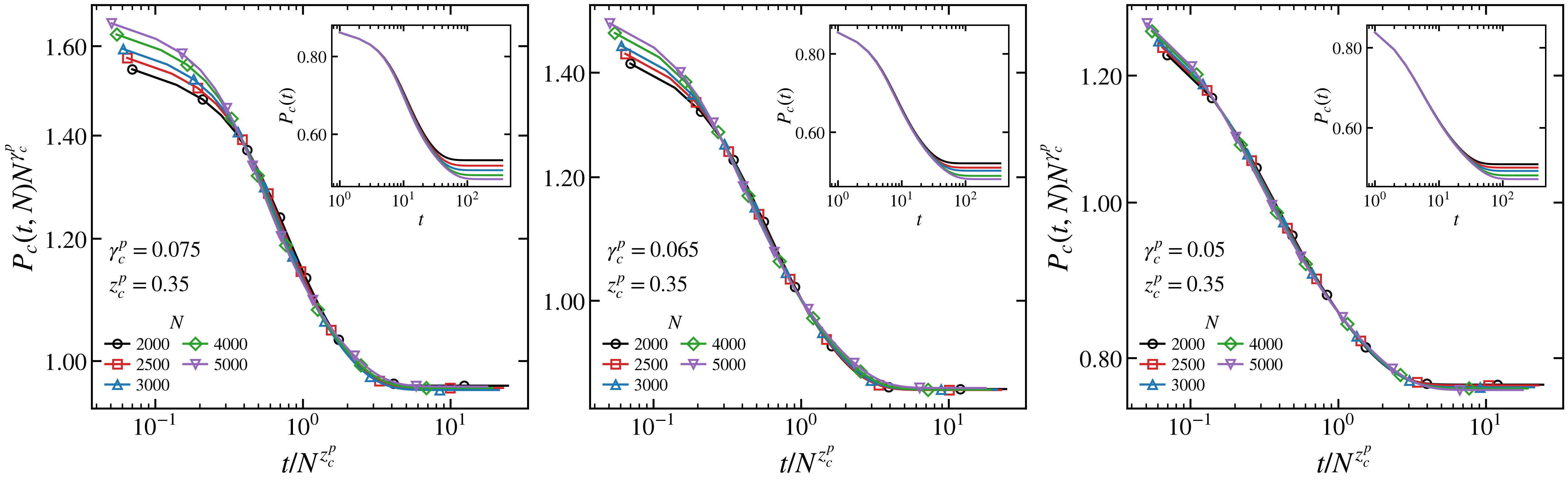}
    \caption{Finite-size scaling of the persistence probability \(P(t)\) for cued pattern initialization at different loading ratios \(\alpha\), according to the scaling ansatz \(P_c(t)=N^{-\gamma^p_c}h(t/N^{z^p_c})\). The scaling exponents \(z^p_c\) =0.35 and \(\gamma^p_c\) = 0.075, 0.065, 0.05 for \(\alpha= 0.180,\ 0.200,\) and \(0.250\), respectively. A data collapse is observed in the relaxation and saturation regimes. The insets show the raw persistence probability \(P_c(t)\) versus \(t\).}
    \label{fig:cue_scling}
\end{figure*}

%this feature is more closely studied below. 
FIG. \ref{fig:cue_scling} insets show that above $\alpha_c$, the persistence probability starts to saturate at different values for different $N$, and that it also decays with time.
%with the dependence becoming more prominent as $\alpha$ increases.

We attempt  a scaling collapse for $\alpha > \alpha_c$ in the form of 
\begin{equation}
       P_c(t,N)=(N)^{-\gamma_c^p}h\left(\frac{t}{N^{z_c^p}}\right),
%    \quad \text{or} \quad
%   P(t,N)=t^{-\theta}g\left(\frac{t}{(\ln N)^z}\right).
\label{persist-cue}
      \end{equation}
      where $h$ is scaling function.
Here the 
the subscript $c$ is used for the cued initial condition chosen.

We observe that only well above $\alpha_c$ a collapse for the entire region is possible.  An initial power law region can be observed which extends as  $\alpha$ is increased. The fitted  exponent obtained in this region  depends on $\alpha$ and approaches the value ($0.15$) obtained in the random case. This is not surprising, as for large $\alpha$, the system effectively develops minima far away from the learned patterns so that the input cued pattern can be treated as random with respect to the energy landscape.

% cue collapse

\begin{figure*}[t]
    \centering
    \begin{minipage}[t]{0.48\textwidth}
        \centering
        \includegraphics[width=0.9\linewidth,height=6.cm]{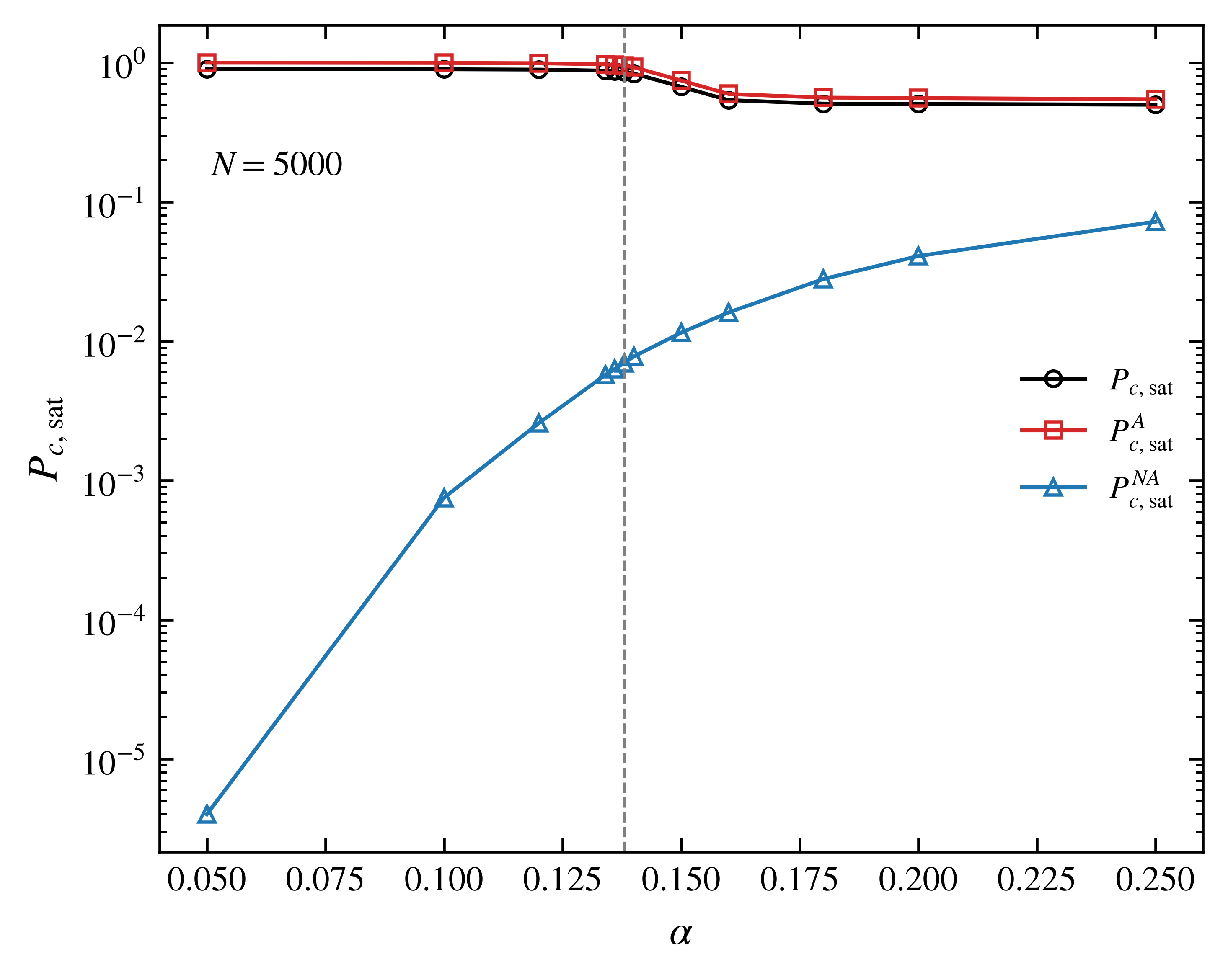}
        \caption{Saturation persistence probability as a function of $\alpha$. The total persistence $P_{c,\mathrm{sat}}$ and the persistence of initially aligned spins $P^A_{c,\mathrm{sat}}$ decrease near $\alpha_c$. The persistence of initially nonaligned spins $P^{NA}_{c,\mathrm{sat}}$ increases with $\alpha$ but it stays at zero.}
        \label{fig:nonaline}
    \end{minipage}
    \hfill
    \begin{minipage}[t]{0.48\textwidth}
        \centering
        \includegraphics[width=0.9\linewidth,height=6.cm,keepaspectratio]{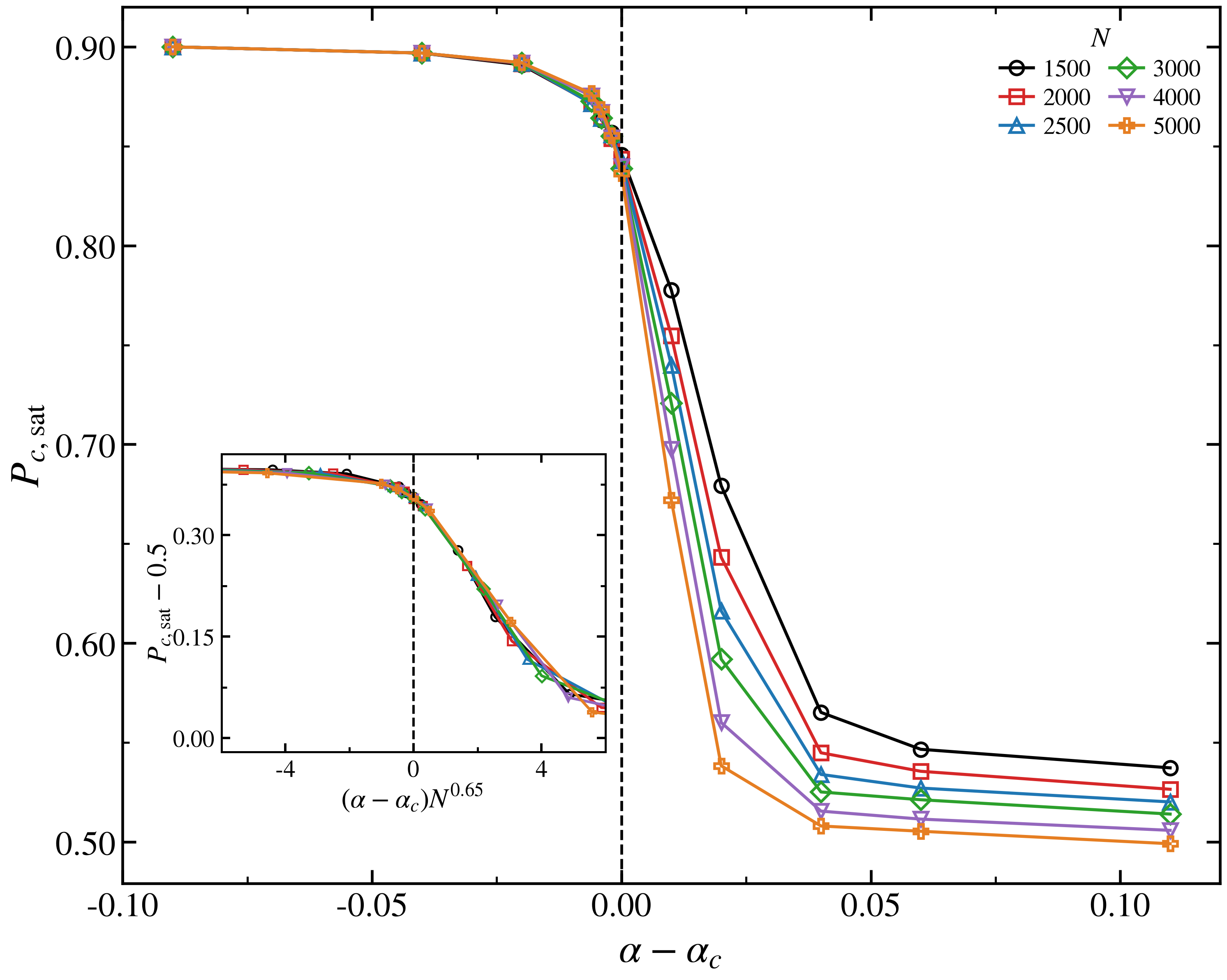}
        \caption{Saturation persistence probability $P_{c,\mathrm{sat}}$ vs $\alpha - \alpha_c$ for the cue initial condition. Inset: data collapse with the rescaled variable $P_{c,\mathrm{sat}}-0.5$ and $(\alpha - \alpha_c)N^{0.65}$. Below $\alpha_c$, $P_{c,\mathrm{sat}}$ does not depend on $N$.}
        \label{fig:cue_sat}
    \end{minipage}
\end{figure*}

%% non_ aline
%%\begin{figure}[h]
%    \centering
%    \includegraphics[width=0.9\linewidth,height=6.cm]{persistance_result/PRE_P_sat_total_A_N5000.png}
%    \caption{Saturation persistence probability as a function of $\alpha$. The total persistence $P_{c,\mathrm{sat}}$ and the persistence of initially aligned spins $P^A_{c,\mathrm{sat}}$ decrease near $\alpha_c$. The persistence of initially nonaligned spins $P^{NA}_{c,\mathrm{sat}}$ increases with $\alpha$ but it stays at zero.} 
%    \label{fig:nonaline}
%\end{figure}
%% P_sat vs alpha

%\begin{figure}[]
%    \centering
 %   \includegraphics[width=0.8\linewidth]{persistance_result/PRE_cue_glauber_P_sat_with_inset.png}
 %   \caption{Saturation persistence probability $P_{c,\mathrm{sat}}$ vs $\alpha - \alpha_c$ for the cue initial condition. Inset: data collapse with the rescaled variable $P_{c,\mathrm{sat}}-0.5$ and$(\alpha - \alpha_c)N^{0.65}$. Below $\alpha_c$ , $P_{c,sat}$ does  not depend on $N$. }
%    \label{fig:cue_sat}
%\end{figure}
%{\color {red} Fig 3 - plot for $\alpha  $= 0.015, 1.2 (or a close value) and 0.142}

We have also separately studied the  persistence probability for spins initially aligned/non-aligned to the learned  pattern. 
Plotting the saturation values as a function of $\alpha$ in FIG. \ref{fig:nonaline}, we note that for the initially non-aligned 
spins, the persistence probability shows a monotonic increase
with $\alpha$. %{\color {red} Can we have a log-linear plot of Fig 5?}. 
On the other hand, the saturation values are high for the aligned spins, and it shows a distinct change as the  critical point is crossed.

Noting the sensitivity of the total persistence probability near $\alpha_c$, we plot (see FIG. \ref{fig:cue_sat}) the saturation values against $\alpha - \alpha_c$ for different values of $N$ and find that the data for $P_{c,sat} - 0.5$, which goes to zero for $\alpha > \alpha_c$, collapse when plotted against $(\alpha-\alpha_c)N^{0.65}$.
This form is reminiscent of finite size scaling in lattices.
%{\color {red} More analysis of inset data reqd}
%This suggests that a correlation length exponent $\nu \approx 1.5$ exists.

\begin{figure*}
    \centering
    \includegraphics[width=1\linewidth]{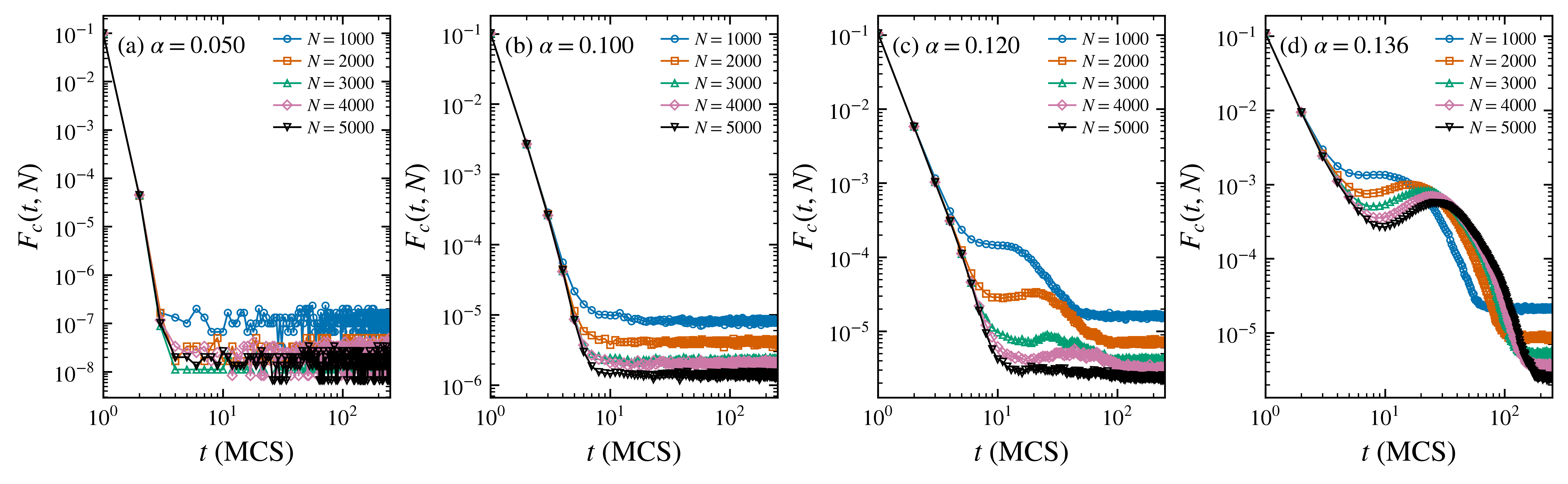}
    \caption{The fraction of spin flip $F_{c}= \frac{N_{flip}}{N}$ for $\alpha< \alpha_c$.}
    %weak interference between stored patterns allows rapid cue correction. Near $\alpha_c$, the hump in $F_{\mathrm{c}}(t)$ may arise from delayed flips as earlier flips destabilize other spins.}
    \label{fig:n_flip_cue_lower_alpha}
\end{figure*}

\begin{figure*}
    \centering
    \includegraphics[width=0.75\linewidth]{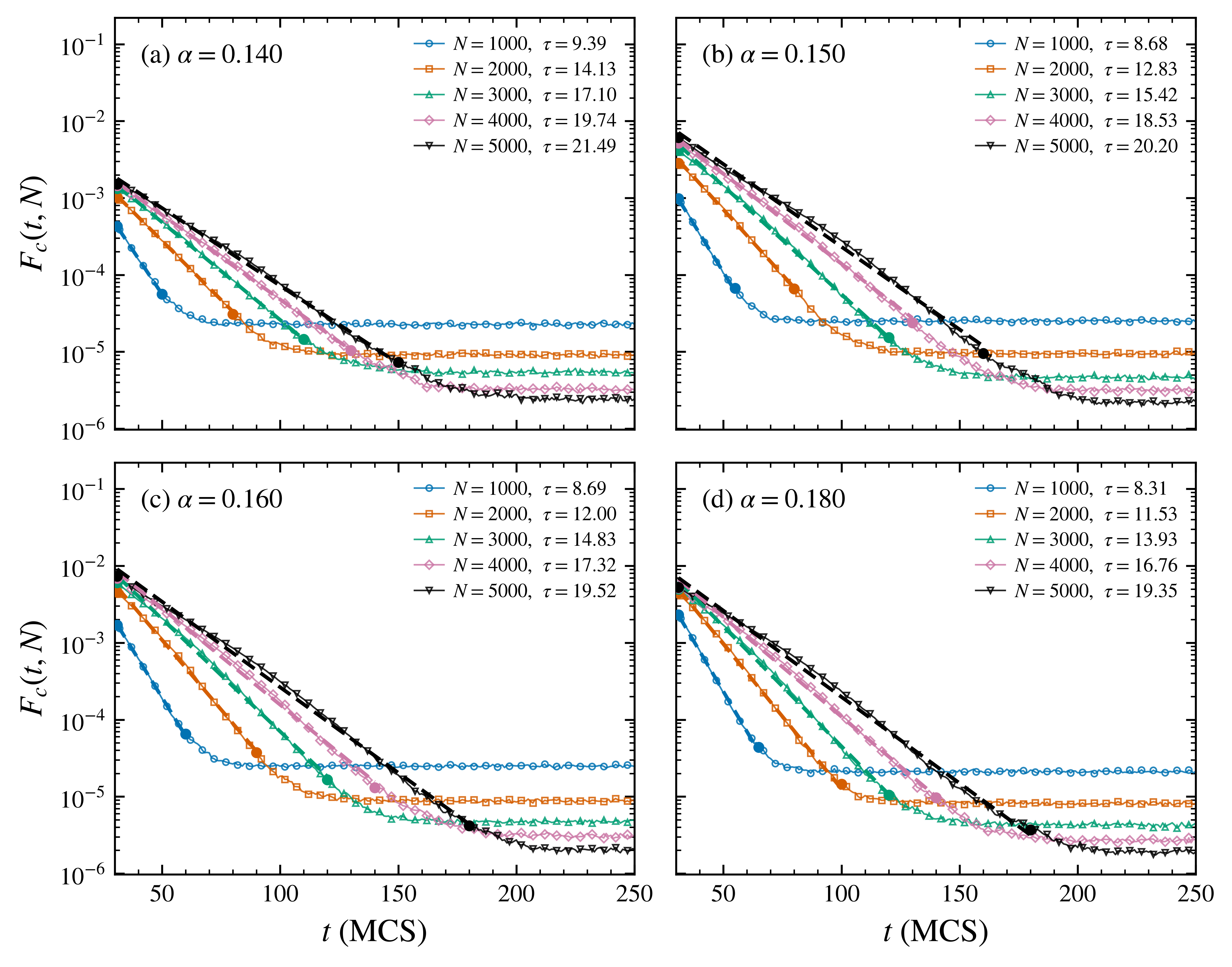}
    \caption{Spin-flip fraction $F_{c}(t,N)=N_{\mathrm{flip}}(t)/N$ for cued initial pattern. Dashed segments show exponential fits, $F_c(t,N)=A\exp(-t/\tau)$, over the approximately linear portions of the log-linear curves before saturation for higher $\alpha$.}
    \label{fig:cue_flip_exp}
\end{figure*}

\begin{figure}
    \centering
    \includegraphics[width=1\linewidth]{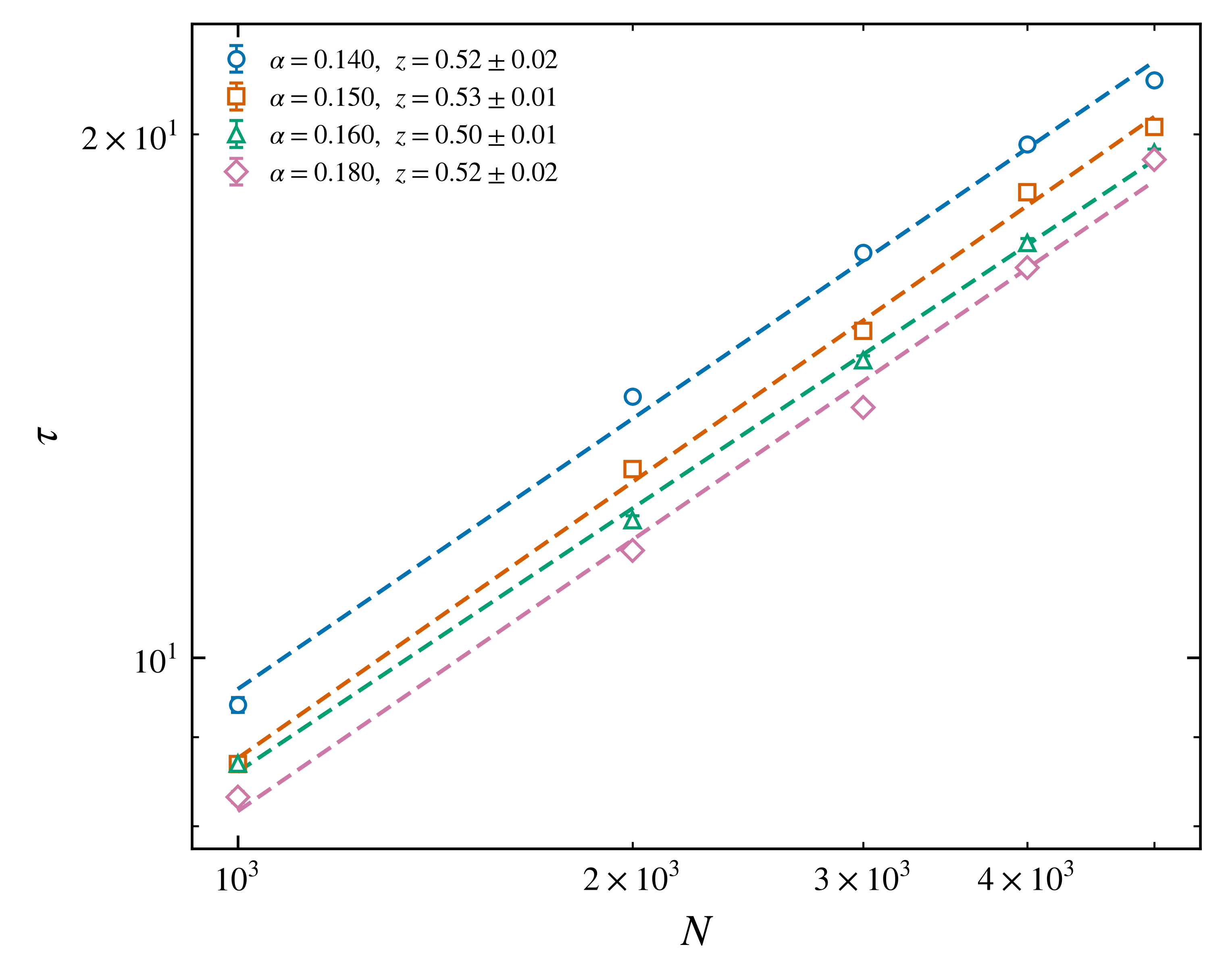}
    \caption{Relaxation time \(\tau\) is function of $N$ for cued initial pattern. The dependence of \(\tau\) on \(N\) follows a power law, \(\tau \sim N^\delta\), with an estimated exponent of \(\delta = 0.52 \pm 0.01\). }
    \label{fig:tau_fit}
\end{figure}

We also estimate \(N_{\text{flip}}\) for the cued initial condition. The fraction of spin flips in this case, \(F_c(t, N) = N_{\text{flip}} / N\), falls rapidly and settles down at late times for small values of \(\alpha \). As $\alpha$ approaches $\alpha_c$, the decay becomes non-monotonic as shown in FIG. \ref{fig:n_flip_cue_lower_alpha}. 
%One possible explanation is that the first flips change the local fields, causing spins that were initially stable to flip a few sweeps later
For higher $\alpha$, $F_c(t)$ decays 
approximately exponentially before reaching the plateau as shown in FIG. \ref{fig:cue_flip_exp}. We estimate the relaxation time $\tau$ by fitting the curves to the form 
\begin{equation}
    F_c(t,N) \sim\exp(-\frac{t}{\tau})
\end{equation}
where  the timescale  $\tau$ increases with system size. The relaxation time follows a power law behavior, $\tau \sim N^{\delta}$, with $\delta = 0.52\pm0.1$ as shown in FIG. \ref{fig:tau_fit}.
%{\color {red} Fig 1 a, b - t range smaller; For small alpha, persistence data show that only the nonaligned spins flip and so within short time it converges to the learneed pattern (Mahua papers); for larger alpha, bottom panel, need more time range. Now $t_{abs}$ will depend on $N$. Can we get a $t_{abs}$ vs $N$ graph? Discussion on the loglinear plot also...}

%For cue initial conditions at low memory loads, the flip fraction $f_{\mathrm{flip}}(t)$ rapidly approaches its late-time plateau. In this regime, weak interference from the other stored patterns allows the network to correct most cue errors within a few Monte Carlo sweeps. As $\alpha$ approaches $\alpha_c$, a shoulder develops at $\alpha=0.120$ and becomes a pronounced hump at $\alpha=0.136$. This transient increase in activity may reflect delayed spin rearrangements: the first flips change the local fields and can destabilize spins that were initially stable. The resulting second stage of flipping prolongs the relaxation.

%\vspace{10cm}

\section{Summary}

In summary, we have studied dynamic properties of the Hopfield model using different initial conditions. A number of exponents have been evaluated.
Surprisingly, this  fully connected (mean-field) model with frustration 
    exhibits power-law persistence, unlike the exponential relaxation often expected in mean-field dynamics as well as in systems with disorder.
We also note that the dynamic exponents appearing in the scaling variables have different values,
the significance of which is yet to be understood. The different initial conditions are shown to have very different results qualitatively. So far, the obtained exponent values are quite different from those known for the Ising model in finite dimensions.

%The fact that we get $g(x) \sim x^{-1.25}$ means $F_r \sim t^{-1.25}$ for $x < 10^{-3}$, i.e.,in the scaling regime.  Now one can argue that  $F_r \sim t^{-z_r^f}$, so  as $z_r^f = 1.2$, we have fairly consistent results.

%\begin{acknowledgments}
%Acknowledge funding and support.
%\end{acknowledgments}

%https://doi.org/10.1080/00018732.2013.803819 (Bray et al)

%https://journals.aps.org/prb/abstract/10.1103/PhysRevB.111.155148;

% Newman and Stein, S Jain (disordered system)

%DOI:https://doi.org/10.1103/PhysRevE.62.7755 (Manoj Ray scaling)

\bibliography{references}
\bibliographystyle{apsrev4-1}
\end{document}